\documentclass[%
    twocolumn,
    showkeys,
    showpacs,
    preprintnumbers,
    aps,
    preprint,
]{revtex-paper}

\usepackage{tikz-cd}

\newcommand{\cond}[2]{\,#1 \left\vert\, #2 \right.} 
\newcommand{\DKL}[2]{D\left(\,#1 \left\Vert\, #2 \right. \right)} 

\begin{document}

\title{Statistical ensembles as probability spaces and coarse graining}

\author{Semyon Potesnov}
\email{potesnov@itp.uni-frankfurt.de}
\affiliation{Institute for Theoretical Physics, Goethe University, Max-von-Laue-Str. 1, D-60438 Frankfurt am Main, Germany}

\date[]{December 2026}

\begin{abstract}

    The article reviews the foundations of classical statistical ensembles within the framework of measure theory.
    Using the maximum entropy principle, the micro-canonical and canonical ensembles are constructed for classical thermodynamic systems.
    This approach allows to write down a conditionally ergodic decomposition for the canonical ensemble, as well as relate the ensembles recursively through a coarse-graining procedure.

\end{abstract}



\maketitle

\section*{Introduction} 

The idea of statistical ensembles is perhaps as old as the first statistical theory for thermodynamics~\cite{Inaba:2015}.
Its conception has enabled the introduction of probability distribution as the principal object, which has been fruitful for a great variety of many-body systems over magnitudes of energy scales~\cite{Landau:1980}.
The interplay of progress in physics and mathematics has allowed to explain ergodicity, equilibrium and other interesting collective phenomena in the probabilistic framework of stochastic processes~\cite{Mejia-Monasterio:2025}.

Despite the success, there are still disputes on the nature of statistical ensembles.
Opponents of the ensemblist approach doubt the existence of \textquote{an infinite number of exactly identical subsystems}~\cite{Landau:1980} because it is in conflict with the apparent uniqueness of individual systems~\cite{McCoy:2018}.
However, they usually agree that it's an \textquote{extremely efficient} approach which is in very good agreement with the thermodynamic formalism~\cite{Goldstein:2019}.
Another door for criticism is opened by the mathematical equivalence of subjective and objective interpretations of statistical mechanics when the information-theoretic entropy is taken as the principal object~\cite{Goldstein:2019}.
In this respect, it should be noted that the derivation of equilibrium distributions of statistical mechanics from subjectivist's maximum entropy principle does not contradict the objective content of such theory as prediction device for an experiment~\cite{Jaynes:1957}.

For practitioners of statistical mechanics, it's common to define the equilibrium state in a closed system by stationary observables~\cite{Landau:1980}.
However, this definition may be too strict for the maximum entropy principle, because it is then impossible for a isolated system that is micro-canonically distributed to transition between equilibrium and non-equilibrium states, so a better definition is required~\cite{Lith:2001}.
On the other hand, for non-isolated systems the Gibbs distribution has become the conventional definition of equilibrium, and it is often employed in diverse statistical models --- from coarse-grained prescriptions of thermodynamics~\cite{Esposito:2012} to phase transitions in interacting systems~\cite{Georgii:2011}.

For theorists of statistical mechanics, ergodic theory is foundational \cite{Kubo:1991}.
Initially, is was proposed to connect the concept of measurement to apparent time-independence of physical systems~\cite{Kubo:1983}.
Over the last century this theory has seen much progress, and Gibbs measures have become the mathematical framework that, on one hand, incorporates ergodicity and equilibrium, and on the other hand, connects thermodynamic phases to different symmetries~\cite{Ruelle:1974}.
Although the initial goal of establishing a strong connection between experimental time average and probability-theoretic space average in the sense of Birkhoff's theorem was never achieved due to various complications, it was confirmed that the large number of interacting components plays a decisive role, at least for very simple systems~\cite{Chibbaro:2014}.
Despite these positive developments, the general focus in physics has shifted away to not-too-large systems and studies of transient effects (e.g. transport coefficients).

Nevertheless, statistical ensembles continue to provide a valuable tool in theorist's toolkit, which brings me to purpose of this article.
I would like to reflect upon statistical ensembles from a measure-theoretic point of view, discussing their probabilistic, information-theoretic and ergodic properties.
My main proposition can be summarised in one sentence: a statistical ensemble is a probability space that represents an experimental setup.
In particular, I discuss micro-canonical and canonical ensembles, their relations to each other and what this has to do with coarse graining.

The article is organised as follows.
In \cref{sec:Measure-theretical-framework} the measure-theoretic framework is introduced and the necessary concepts from probability theory (\labelcref{sec:Applications-in-probability-theory}), information theory (\labelcref{sec:Applications-in-information-theory}), ergodic theory (\labelcref{sec:application-to-ergodic-theory}) are discussed.
Then, in \cref{sec:Statistical-ensembles-for-classical-thermodynamics} the micro-canonical ensemble (\labelcref{sec:Micro-canonical-ensembles}) and the canonical ensemble (\labelcref{sec:Canonical-ensembles}) are presented and their relations to each other (\labelcref{sec:Relations-between-micro-canonical-and-canonical-ensembles}) are shown.
Finally, \cref{sec:Conclusions} concludes this work.

\section{Measure-theoretical framework} \label{sec:Measure-theretical-framework}

\subsection{Algebras of sets and measurable spaces} \label{sec:Algebras-of-sets-and-measurable-spaces}

    Let $X$ be a non-empty set.
    The starting point is the subset $\mathfrak{S}$ of a power set of $X$.
    Intersecting and taking unions of sets, the complement of any set (with respect to $X$) may be defined, and if $\mathfrak{S}$ is closed under complements and countable unions, then this collection (of sets) defines a $\sigma$-algebra.
    \footnote{In this section I follow~\citet{Klenke:2014}.
    Usually, the complement relates to the empty set by $\emptyset^{c} = X$, $X^{c} = \emptyset$. This way, both $\emptyset$ and $X$ are elements of $\mathfrak{S}$.}
    In the following, the space $(X, \mathfrak{S})$ is measurable when the collection $\mathfrak{S}$ is a $\sigma$-algebra on $X$.

    Given all elements of $\mathfrak{S}$ are disjoint, a mapping $\mu : \mathfrak{S} \to [0, \infty]$ is called measure on $(X, \mathfrak{S})$, if
    \[
     \mu(\emptyset) = 0\;,
     \quad \mu \left( \bigcup_{i=1}^{\infty} x_i \right) = \sum_{i=1}^{\infty} \mu(x_i) \;.
    \]
    Then, $(X, \mathfrak{S}, \mu)$ is called measure space.
    If $\mu$ may be represented as
    \[
        \mu(\Omega) = \int_{\Omega} \nu(\dd{x}) \rho(x)
    \]
    for any $\Omega \subset X$, then $\rho(x)$ is a density of $\mu$ with respect to $\nu$, assuming the integral is defined.

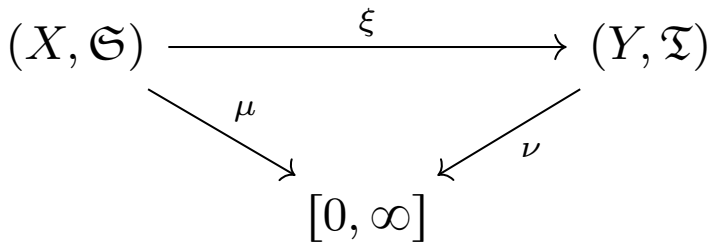
\begin{figure}[htbp]
        \begin{tikzcd}
            (X, \mathfrak{S}) \arrow[rr, "\xi"] \arrow[dr, "\mu"] & & \arrow[ld, "\nu"] (Y, \mathfrak{T}) \\
            & {[0, \infty]} &
        \end{tikzcd}
        \caption{Commutative diagram that defines the push-forward measure $\nu = \mu \circ \xi^{-1}$.}
        \label{fig:commutative-diagram:push-forward-measure}
    \end{figure}

    Let $\xi : (X, \mathfrak{S}) \to (Y, \mathfrak{T})$ be an invertible mapping of measurable spaces.
    If for any $y \in \mathfrak{T}$ holds $\xi^{-1}(y) \in \mathfrak{S}$, then $\xi$ is called measurable.
    Notice that $\xi^{-1}$ is measurable, if $\xi(x) \in \mathfrak{T}$ holds for any $x \in \mathfrak{S}$, and the measure on $(Y, \mathfrak{T})$ which makes this possible is $\mu \circ \xi^{-1}$, the so-called push-forward measure, cf. \cref{fig:commutative-diagram:push-forward-measure}.
    The push-forward measure $\mu \circ \xi^{-1}$ gives rise to the composition law of measurable mappings,
    \begin{equation} \label{eq:random-variables:composition-law}
        \left< O \circ \xi \right>_{\mu} = \int_{Y} \underbrace{ (\mu \circ \xi^{-1}) }_{ \nu }(\dd{y})\, O(y)
    \;,
    \end{equation}
    assuming $O$ is integrable.

\subsection{Applications in probability theory} \label{sec:Applications-in-probability-theory}

    Let $(X, \mathfrak{S})$ be measurable.
    In probability theory, any $x \in \mathfrak{S}$ is associated to an observable event, and the probability $P(x) \in [0, 1]$ is determined by a measure $P$ satisfying $P(X) = 1$.
    In this case, $(X, \mathfrak{S}, P)$ is known as probability space.

    A measurable mapping $\xi : (X, \mathfrak{S}) \to (Y, \mathfrak{T})$ is called a random variable, and its expectation with respect to the above probability space is defined by
    \[
        \left< \xi \right>_{P} = \int_{X} P(\dd{x})\, \xi(x)
    \;.
    \]
    The probability distribution of $\xi$ is then defined by ${P \circ \xi^{-1}}$, cf. \cref{eq:random-variables:composition-law}.
    This means, the indicator function $\mathbf{1}_{\Omega \subset X}(x)$ is a random variable which has $\left< \mathbf{1}_{\Omega} \right>_{P} = P(\Omega)$.

    Finally, a collection $(\xi_0, \ldots, \xi_T)$ of random variables on a suitable $(X, \mathfrak{S})$ defines a stochastic process.
    If the probability distribution of $(\xi_t, \ldots, \xi_{t + T})$ coincides with $(\xi_{s}, \ldots, \xi_{s + T})$ for any $t, s \in [0, T]$, this stochastic process is called stationary.

\subsection{Applications in information theory} \label{sec:Applications-in-information-theory}

Let $(X, \mathfrak{S}, P)$ be a probability space.
The Shannon-Gibbs entropy is defined by
\[
    H(P) = \left< \ln \frac{1}{p} \right>_{P}
\;,
\]
where $p(x)$ is a probability density of $P$, cf. \textcite{Jaynes:1957}.
Thus, $H(p)$ may be interpreted as average amount of surprise for each event $x \in \mathfrak{S}$.
    \footnote{Intuitively, events with $p(x) = 1$ are unsurprising.}

Consider another probability distribution $Q$ on $(X, \mathfrak{S})$ with density $q(x)$.
The Kullback-Leibler divergence,
\begin{equation} \label{eq:Kullback-Leibler-divergence:cross-entropy}
    \DKL{P}{Q}
    = \left< \ln \frac{p}{q} \right>_{P}
    = \left< \ln \frac{1}{q} \right>_{P} - H(P)
\;,
\end{equation}
also known as relative entropy~\cite{Melendez:2014}, quantifies how distant from $P$ the distribution $Q$ is via the contribution of cross-entropy.
Observe that this distance is zero when the cross-entropy attains its maximum value, and it may be shown that $\DKL{P}{Q} \ge 0$ holds in general.

\subsection{Applications in ergodic theory} \label{sec:application-to-ergodic-theory}

Let $(X, \mathfrak{S}, P)$ be a probability space, and $\xi : (X, \mathfrak{S}) \to (X, \mathfrak{S})$ be measurable.
The $\sigma$-algebra $\mathfrak{I} \subset \mathfrak{S}$ is called an invariant $\sigma$-algebra, if $\mathfrak{I} = \left\{ \cond{\Omega \in \mathfrak{S}}{\xi^{-1} \Omega = \Omega} \right\}$.
    \footnote{Here I follow~\citet{Pollicott:1998,Arnold-Avez:1989}.}

Consider $\xi_t$ in place of $\xi$, and let $\left\{ \xi_t \right\}$ form a group with respect to $t \in \mathbb{R}$.
Then, $\left\{ \xi_{t} \right\}$ is called flow, and $(X, \mathfrak{S}, P, \left\{ \xi_t \right\})$ is a dynamical system.
The measure ${P : \mathfrak{I} \to [0, 1]}$ is called $\left\{ \xi_t \right\}$-invariant, if $\mathfrak{I}$ is an invariant $\sigma$-algebra.
Further, $P$ is $\left\{ \xi_t \right\}$-ergodic, if $P$ is $\left\{ \xi_t \right\}$-invariant and $P(\Omega) \in \left\{ 0, 1 \right\}$ holds for any $\Omega \in \mathfrak{I}$.

Let $A$ be a random variable on $(X, \mathfrak{S})$.
Further, let $P$ be a probability measure on $\mathfrak{I}$ and denote by $P(\cond{x}{y}) = P(x \cap y) / P(y)$ the conditional probability (measure) of $x \in \mathfrak{I}$ given $y \in \mathfrak{I}$.
Birkhoff's theorem (for invariant measures) states that, if $P$ is $\left\{ \xi_t \right\}$-ergodic, then
\begin{equation} \label{eq:Birkhoff-theorem}
     \lim_{T \to \infty} \frac{1}{T} \int_{0}^{T} \dd{t} A(\xi_t x)
     = \int_{X} P(\cond{\dd{\omega}}{\mathfrak{I}})\, A(\omega)
\end{equation}
holds for almost all initial conditions $x \in X$.
Note that $A(\xi_t x)$ may be identified with the value $A_{t}(x)$ of a stochastic process $(A_0, \ldots, A_{T})$ on $(X, \mathfrak{S}) \times [0, T]$.
By \cref{eq:random-variables:composition-law},
\[
    \left< A_t \right>_{P} = \int_{X} \underbrace{ P \circ \xi_{-t}(\dd{x}) }_{ P(\dd{x}) } A_0(x)
\]
holds for any $t \in [0, T]$ which makes this process stationary.

\section{Statistical ensembles for classical thermodynamics} \label{sec:Statistical-ensembles-for-classical-thermodynamics}

In the following, $\Upgamma$ denotes a space carrying a topology, $\mathfrak{B}(\Upgamma)$ is the generated Borel $\sigma$-algebra and $\lambda$ is the corresponding Lebesgue-Borel measure.

\subsection{Micro-canonical ensembles} \label{sec:Micro-canonical-ensembles}

Let $\big( \Upgamma, \mathfrak{B}(\Upgamma), P \big)$ be a probability space.

\subsubsection{Maximum entropy probability distribution}

Suppose $p$ is the density of $P$ with respect to $\lambda$, and consider
\begin{multline} \label{eq:maximisation:micro-canonical}
    \delta \big( H(P) - f_0 \left( P(\Upgamma) - 1 \right) \big) \\
    = \int_{\Upgamma} \lambda(\dd{\omega})\, \delta p(\omega) \left( - \ln p(\omega) - 1 - f_0 \right) \;.
\end{multline}
Assuming $p(\omega)$ is compactly supported on $\Upgamma_{\{\mathcal{A}_i\}} \subset \Upgamma$, setting this equation to zero and solving yields
\begin{equation} \label{eq:micro-canonical-ensemble:distribution}
    P_{\left\{ \mathcal{A}_i \right\}}(\Omega)
    = \int_{\Omega} \lambda(\dd{\omega}) \frac{1}{Z_{\left\{ \mathcal{A}_i \right\}}} \mathbf{1}_{\Upgamma_{\left\{ \mathcal{A}_i \right\}}}(\omega)
\end{equation}
as the maximum entropy distribution, where $Z_{\left\{ \mathcal{A}_i \right\}} = \int_{\Upgamma_{\left\{ \mathcal{A}_i \right\}}} \lambda(\dd{\omega})$.
    \footnote{Statistical degeneracies like $\frac{1}{\fact{N}}$ are omitted from the measure, but may be trivially incorporated into $\mathfrak{B}(\Upgamma)$ in practical calculations.}
This probability measure is known as the micro-canonical distribution (uniform on $\Upgamma_{\left\{ \mathcal{A}_i \right\}}$).
In fact, \cref{eq:micro-canonical-ensemble:distribution} may be written as a conditional probability distribution,
\begin{equation} \label{eq:micro-canonical-ensemble:distribution:conditional}
    P(\cond{\Omega}{\Upgamma_{\left\{ \mathcal{A}_i \right\}}})
    = \frac{\lambda \left( \Omega \cap \Upgamma_{\left\{ \mathcal{A}_i \right\}} \right)}{\lambda \left( \Upgamma_{\left\{ \mathcal{A}_i \right\}} \right)}
\;,
\end{equation}
and the probability space $\big( \Upgamma, \mathfrak{B}(\Upgamma), P(\cond{\Omega}{\Upgamma_{\left\{ \mathcal{A}_i \right\}}}) \big)$ represents the micro-canonical statistical ensemble.

As \cref{eq:micro-canonical-ensemble:distribution:conditional} shows, $0 < \lambda(\Upgamma_{\left\{ \mathcal{A}_i \right\}}) < \infty$ must hold in order the micro-canonical distribution to be well defined.
For example, the energy band $\left\{ \cond{\omega \in \mathfrak{B}(\Upgamma)}{\mathcal{E} \le E(\omega) \le \mathcal{E} + \Delta} \right\}$ satisfies the above inequality as a compact manifold which has finite Lebesgue-Borel measure.
    \footnote{On the contrary, the Lebesgue-Borel measure of $\Upgamma_{\mathcal{E}} = \left\{ \cond{\omega \in \mathfrak{B}(\Upgamma)}{E_i(\omega) = \mathcal{E}_i} \right\}$ is zero, so the correct micro-canonical distribution would be $\Omega \mapsto \frac{1}{Z_{\mathcal{E}}} \int_{\Omega \cap \Upgamma_{\mathcal{E}}} \sigma(\dd{\omega}) \frac{1}{\left| \nabla E(\omega) \right|}$, where $\sigma$ is the surface measure of  $\Upgamma_{\mathcal{E}}$.
        However, it may be shown that this reduces to \cref{eq:micro-canonical-ensemble:distribution} by the coarea formula.
}

\subsubsection{Boltzmann's entropy and Kullback-Leibler divergence}

Evaluating $H(P_{\left\{ \mathcal{A}_i \right\}})$ using \cref{eq:micro-canonical-ensemble:distribution}, one may show that
\begin{equation} \label{eq:Boltzmann-entropy}
    H(P_{\left\{ \mathcal{A}_i \right\}}) = \ln Z_{\left\{ \mathcal{A}_i \right\}}
\;.
\end{equation}
The right-hand side is known as Boltzmann's entropy, because $Z_{\left\{ \mathcal{A}_i \right\}}$ was initially derived by Boltzmann based on the assumption of a very large number of gas molecules, cf.~\citet{Goldstein:2019}.
Nowadays, $Z_{\left\{ \mathcal{A}_i \right\}}$ is known as the (micro-state) partition sum.

Note that, as shown in \cref{eq:Kullback-Leibler-divergence:cross-entropy}, the Kullback-Leibler divergence vanishes when the cross-entropy and the entropy coincide.
In this case,
\[
    \DKL{P_{\left\{ \mathcal{A}_i \right\}}}{Q} = \left< \ln \frac{1}{q} \right>_{P_{\left\{ \mathcal{A}_i \right\}}} - \ln Z_{\left\{ \mathcal{A}_{i} \right\}}
\]
becomes zero, only if $Q$ is uniform when restricted to $\Upgamma_{\left\{ \mathcal{A}_i \right\}}$.

\subsection{Canonical ensembles} \label{sec:Canonical-ensembles}

Consider $\big( \Upgamma, \mathfrak{B}(\Upgamma) \big)$ as measurable, and suppose $\{ A_i \}$ are the only relevant random variables.

\subsubsection{Maximum-entropy probability distribution}

Let $\{ \mathcal{A}_i \}$ denote the expectations of $\left\{ A_i \right\}$ with respect to the probability space $\big( \Upgamma, \mathfrak{B}(\Upgamma), P \big)$.
The maximum entropy distribution that results from
\[
    \delta \bigg( - \left< \ln p \right>_{P}
        - f_0 \left( P(\Upgamma)  - 1 \right)
        - \sum_{i} f_i \left( \left< A_i \right>_{P} - \mathcal{A}_i \right) \bigg) = 0
\]
reads
\begin{gather*}
    P_{\left\{ f_i \right\}}(\Omega) = \int_{\Omega} \lambda(\dd{\omega})\, \frac{1}{Z(\left\{ f_i \right\})} \exp \left( - \sum_{i} f_i A_i(\omega) \right) \;,
\end{gather*}
where $Z(\left\{ f_i \right\}) = \left< e^{- \sum_{i} f_i A_i} \right>_{\lambda}$ is the generating function of $P_{\left\{ f_i \right\}}$.
As $\left\{ f_i \right\}$ are Lagrange multipliers, they must be determined from
\begin{equation} \label{eq:canonical-ensemble:entropy}
    H(P_{\left\{ f_i \right\}}) = \ln Z(\left\{ f_i \right\}) + \sum_{j} f_j \underbrace{ \left< A_j \right>_{P_{\left\{ f_i \right\}}} }_{ \mathcal{A}_j }
    \;,
\end{equation}
that is, $f_j = \fdv{}{{\mathcal{A}_j}} H(P_{\left\{ f_i \right\}})$, cf. \textcite{Jaynes:1957}.

Intuitively, $\left\{ f_i \right\}$ act as forces which restrict $\Upgamma$ to a subspace where $\left< A_i \right> - \mathcal{A}_i = 0$ is satisfied, and \cref{eq:random-variables:composition-law} allows to evaluate any observable $O(\left\{ A_i \right\})$ via the expectation with respect to the distribution of $\left\{ A_i \right\}$.

Naturally, the probability space $\big( \Upgamma, \mathfrak{B}(\Upgamma), P_{\left\{ f_i \right\}} \big)$ represents the canonical statistical ensemble.
For example, let $P_{\beta, \beta p, -\beta \mu}$ be the maximum entropy distribution for a thermodynamic system constrained by inverse temperature $\beta$, (temperature-weighted) pressure $\beta p$ and thermal potential $-\beta \mu$.
The entropy of such canonical distribution is then given by $\ln Z + \beta \left< E \right> + \beta p \left< V \right>  - \beta \mu \left< N \right>$.
Here, the energy $E$, volume $V$, particle number $N$ are random variables on $\big( \Upgamma, \mathfrak{B}(\Upgamma) \big)$.

\subsubsection{Free energy and the Kullback-Leibler divergence}

If we identify $H$ with the thermodynamic entropy, then the right-hand side of
\[
    - \ln Z(\left\{ f_i \right\}) = \underbrace{ \sum_{j} f_j \left< A_j \right>_{P_{\left\{ f_i \right\}}} - H(P_{\left\{ f_i \right\}}) }_{ F\left( P_{\left\{ f_i \right\}} \right) } \;,
\]
cf. \cref{eq:canonical-ensemble:entropy}, must be identical to the thermodynamic free energy (in units of temperature).

Further, if $Q$ is the initial probability distribution on $\big( \Upgamma, \mathfrak{B}(\Upgamma) \big)$, then \cref{eq:Kullback-Leibler-divergence:cross-entropy} simplifies for the canonical distribution as
\[
    \DKL{Q}{P_{\left\{ f_i \right\}}}
    = \underbrace{ \sum_j f_j \left< A_j \right>_{Q} - H(Q) }_{ F(Q) } - F(P_{\left\{ f_i \right\}}) \;.
\]
Since $\DKL{Q}{P_{\left\{ f_i \right\}}}$ quantifies how distant $P_{\left\{ f_i \right\}}$ is from $Q$, we have the inequality $F(Q) \ge F(P_{\left\{ f_i \right\}})$.
As $Q$ was arbitrary, $P_{\left\{ f_i \right\}}$ minimises the free energy.

\subsection{Relations between micro-canonical and canonical ensembles} \label{sec:Relations-between-micro-canonical-and-canonical-ensembles}

Let $\big( \Upgamma, \mathfrak{B}(\Upgamma), P \big)$ be the probability space.

\subsubsection{Energy representation of the canonical ensemble} \label{sec:energy-representation-of-the-canonical-ensemble}

Let $E$ be a random variable on $\big( \Upgamma, \mathfrak{B}(\Upgamma) \big)$.
If ${\left< E \right>_{P} - \mathcal{E} = 0}$ is the only relevant constraint that is enforced by $\beta$, then
\begin{equation}
    \label{eq:canonical-distribution:energy}
    P_{\beta}(\Omega) = \int_{\Omega} \lambda(\dd{\omega})\, \frac{1}{Z(\beta)} e^{-\beta E(\omega)}
\end{equation}
is the resulting maximum entropy distribution and $Z(\beta) = \left< e^{-\beta E} \right>_{\lambda}$ is its generating function.
Hence, $\big( \Upgamma, \mathfrak{B}(\Upgamma), P_{\beta} \big)$ represents the canonical ensemble.

If $E$ should describe the energy of the ensemble, then $E(\omega) \ge 0$ must hold for any $\omega \in \mathfrak{B}(\Upgamma)$.
By \cref{eq:random-variables:composition-law}, $Z(\beta)$ reads
\begin{equation} \label{eq:canonical-distribution:push-forward-measure}
    \left< e^{-\beta E} \right>_{\lambda}
    = \int_{[0, \infty)} (\lambda \circ E^{-1})(\dd{\varepsilon})\, e^{-\beta \varepsilon}
\;,
\end{equation}
where $\lambda \circ E^{-1}$ is a push-forward measure.
Notice that this is the Laplace transform of $\lambda \circ E^{-1}$.
On the other hand, let $E(\omega) = \varepsilon$ hold for $\omega \in \Upgamma_{\varepsilon}$, such that $\Upgamma = \bigcup_{\varepsilon} \Upgamma_{\varepsilon}$.
Then, $\mathbf{1}_{\Upgamma}$ is resolved by $\int_{[0, \infty)} \dd{\lambda} \mathbf{1}_{\Upgamma_{\varepsilon}}$, and hence
\begin{equation} \label{eq:canonical-distribution:energy-representation:partition}
    Z(\beta)
    = \int_{[0, \infty)} \lambda(\dd{\varepsilon}) \underbrace{ \left( \int_{\Upgamma} \lambda(\dd{\omega}) \mathbf{1}_{\Upgamma_{\varepsilon}}(\omega) \right) }_{ Z_{\varepsilon} } e^{-\beta \varepsilon}
\;.
\end{equation}
By comparison of \cref{eq:canonical-distribution:push-forward-measure,eq:canonical-distribution:energy-representation:partition}, $Z_{\varepsilon}$ is clearly the density of $\lambda \circ E^{-1}$ with respect to $\lambda$.
Note that $Z(\beta)$ is known as the partition function.
Since $Z_{\varepsilon}$ is the number of states with positive energy $\varepsilon$,
    \footnote{Another common name for $Z_{\varepsilon}$ found in literature is the density of states, cf. \citet{Kubo:1983}.}
it is suggesting to call \cref{eq:canonical-distribution:energy-representation:partition} the energy representation of the partition function.

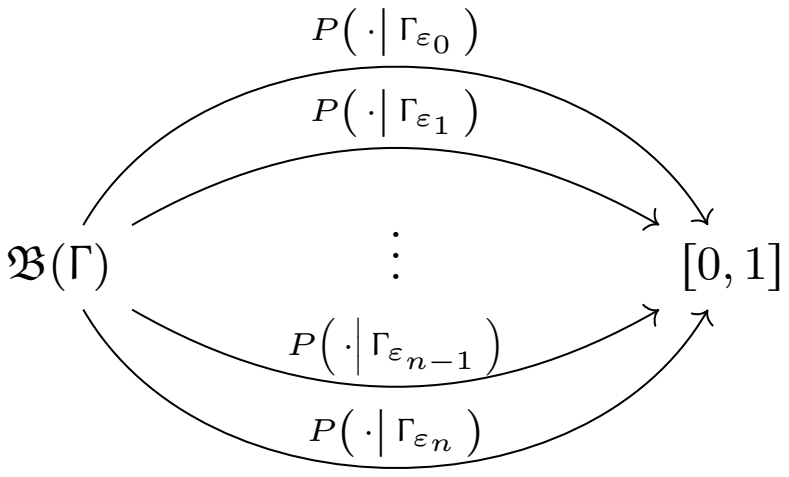
\begin{figure}[htbp]
    \begin{tikzcd}
        \arrow[rrrr, bend left=60, "P\left(\cond{\cdot}{\Upgamma_{\varepsilon_0}}\right)"] \arrow[rrrr, bend left=30, "P\left(\cond{\cdot}{\Upgamma_{\varepsilon_1}}\right)"] \arrow[rrrr, bend right=30, "P\left(\cond{\cdot}{\Upgamma_{\varepsilon_{n-1}}}\right)"] \arrow[rrrr, bend right=60, "P\left(\cond{\cdot}{\Upgamma_{\varepsilon_n}}\right)"] \mathfrak{B}(\Upgamma) & & \vdots & & {[0, 1]}
    \end{tikzcd}
    \caption{\enquote{Bundle} of micro-canonical distributions.}
    \label{fig:bundle-of-micro-canonical-distributions}
\end{figure}

As mentioned, $P(\cond{\cdot}{\Upgamma_{\varepsilon}})$ defines a micro-canonical distribution uniform on $\Upgamma_{\varepsilon}$.
Since $Z_{\varepsilon} = \lambda(\Upgamma_{\varepsilon})$, using \cref{eq:micro-canonical-ensemble:distribution:conditional,eq:canonical-distribution:energy-representation:partition} one may show that
\begin{equation} \label{eq:canonical-distribution:ergodic-decomposition}
    P_{\beta}(\Omega)
    = \int_{[0, \infty)} \underbrace{ \lambda(\dd{\varepsilon}) Z_{\varepsilon} e^{-\beta \varepsilon} }_{ \eta_{\beta}(\dd{\varepsilon)} } \frac{1}{Z(\beta)}  P(\cond{\Omega}{\Upgamma_{\varepsilon}})
\;.
\end{equation}
Thus, the canonical ensemble is a \enquote{bundle} of micro-canonical ensembles \enquote{weighted} by $\eta_{\beta}$.
If $\left\{ P\left(\cond{\cdot}{\Upgamma_{\varepsilon_i}} \right) \right\}$ is the set of relevant micro-canonical distributions, the \enquote{bundle} may be visualised as in \cref{fig:bundle-of-micro-canonical-distributions}.

Finally, notice that $\frac{1}{Z(\beta)} \eta_{\beta}(\varepsilon)$ is a probability measure for $\varepsilon \in \mathfrak{B}\big([0, \infty) \big)$ due to \cref{eq:canonical-distribution:energy-representation:partition}.
Then, $\mathcal{P}_{\beta}(\xi) = \frac{1}{Z(\beta)} \int_{[0, \infty)} \eta_{\beta}(\dd{\varepsilon}) \xi(\varepsilon)$ defines a projection operator, since $\mathcal{P}_{\beta} \circ \mathcal{P}_{\beta} (\xi) = \mathcal{P}_{\beta}(\xi)$ holds for any integrable $\xi$.

\subsubsection{Coarse graining the micro-canonical ensemble} \label{para:coarse-graining}

Let $\Upgamma = \Upgamma_1 \times \Upgamma_2$ and assume $E(\Omega_1 \times \Omega_2)$ reduces to $E(\Omega_1) + E(\Omega_2)$ for any $\Omega_1 \in \mathfrak{B}(\Upgamma_1)$ and $\Omega_2 \in \mathfrak{B}(\Upgamma_2)$.
Since $\left< E \right>_{P_{\mathcal{E}}} = \mathcal{E}$, there exists a set $\Upgamma_{\mathcal{E} - E(\Omega_1)} = \left\{ \cond{\Omega \in \mathfrak{B}(\Upgamma_2)}{E(\Omega_2) = \mathcal{E} - E(\Omega_1) \right\}}$ for any fixed $\Omega_1$.

Let $Q$ be a probability measure on $\mathfrak{B}(\Upgamma_1)$ that results from integrating out $\Upgamma_2$ from $\big( \Upgamma_1 \times \Upgamma_2, \mathfrak{B}(\Upgamma_1 \times \Upgamma_2), P_{\mathcal{E}} \big)$.
Then,
\begin{multline*}
    Q(\Omega_1)
    = \int_{\Upgamma_2} \lambda(\dd{\omega_2})\, P_{\mathcal{E}}(\Omega_1 \times \omega_2) \\
    = \int_{\Omega_1} \lambda(\dd{\omega_1})\, \frac{1}{Z_{\mathcal{E}}} \underbrace{ \int_{\Upgamma_2} \lambda(\dd{\omega_2})\, \mathbf{1}_{\Upgamma_{\mathcal{E} - E(\omega_1)}} }_{ Z_{\mathcal{E} - E(\omega_1)} }
\;.
\end{multline*}
By \cref{eq:Boltzmann-entropy}, $Z_{\mathcal{E} - E(\omega_1)}$ may be written as $e^{H\big( P_{\mathcal{E} - E(\omega_1)} \big)}$.
Expanding the exponent around $\mathcal{E}$ yields
\begin{widetext}
\[
    Z_{\mathcal{E} - E(\omega_1)}
    = \exp \left( H(P_{\mathcal{E}}) + \pdv{H(P_{\varepsilon})}{{\varepsilon}} \eval_{\varepsilon \to \mathcal{E}} (-E(\omega_1)) + \pdv[2]{H(P_{\varepsilon})}{{\varepsilon}} \eval_{\varepsilon \to \mathcal{E}} (-E(\omega_1))^2 + \order{E(\omega_1)^3} \right)
\;.
\]
\end{widetext}
Since $\left< E \right>_{P_{\varepsilon}}$ is implicitly constrained by $\varepsilon$, we have
\begin{equation} \label{eq:maximisation:for-coarse-graining}
    \pdv{H(P_{\varepsilon})}{{\varepsilon}}
    = \pdv{{\varepsilon}} \bigg( H(P) - \beta \left( \left< E \right>_{P} - \varepsilon \right) \bigg) \eval_{P \to P_{\varepsilon}}
\;,
\end{equation}
which results in $+\beta$.
Assuming $\mathcal{E} \gg E(\omega_1)$, all $\order{E(\omega_1)^2}$ terms may be neglected.
    \footnote{By \cref{eq:maximisation:for-coarse-graining}, $\pdv[2]{H(P_{\varepsilon})}{{\varepsilon}} = \pdv{\beta}{{\varepsilon}}$.
    In thermodynamics, $\beta$ -- the inverse temperature -- is known to vary slowly with mean energy when the heat bath is large enough \cite{Landau:1980}.}
Thus, $Q$ reduces to
\begin{equation} \label{eq:canonical-distribution:from-coarse-graining}
    Q(\Omega_1) = \int_{\Omega_1} \lambda(\dd{\omega}) \frac{1}{Z_{1}} e^{-\beta E_1(\omega)}
\;,
\end{equation}
where $Z_1 = Z_{\mathcal{E}} e^{-H(P_{\mathcal{E}})}$ is the new normalisation constant, such that $Q$ is a probability measure.
The probability space $\big( \Upgamma_1, \mathfrak{B}(\Upgamma_1), Q \big)$ may be recognised as a canonical ensemble.

Intuitively, $\mathfrak{B}(\Upgamma_1)$ and $\mathfrak{B}(\Upgamma_2)$ consist of configurations of micro-states in an arbitrary subsystem and in the surrounding heat bath, respectively.
The assumptions for derivation of \cref{eq:canonical-distribution:from-coarse-graining} correspond to the realisation $\mathfrak{B}(\Upgamma_2)$ is much larger than $\mathfrak{B}(\Upgamma_1)$, therefore, in order to uncover relevant information about the subsystem, the heat bath should be integrated out.
This may be seen as an instance of coarse graining discussed further below.

Last but not least, note that $E(\Omega_1 \cup \Omega_2) = E(\Omega_1) + E(\Omega_2)$ holds only if the subsystem's configuration $\Omega_1 \in \mathfrak{B}(\Upgamma_1)$ does not depend strongly on the heat bath configuration $\Omega_2 \in \mathfrak{B}(\Upgamma_2)$.
For example, \citet{Glimm:1987} presents an analogous derivation of \cref{eq:canonical-distribution:from-coarse-graining} for a perfect gas heat bath, assuming weak coupling to the subsystem.

\subsubsection{Nested partition function in the energy representation} \label{sec:nested-partition-function-in-the-energy-representation}

Previous \namecref{para:coarse-graining} has shown that the micro-canonical distribution (uniform on $\Upgamma_{\mathcal{E}}$) includes the canonical distribution on $\Upgamma \subset \Upgamma_{\mathcal{E}}$ by coarse graining.
On the other hand, as shown in \cref{fig:bundle-of-micro-canonical-distributions}, the canonical ensemble on $\Upgamma$ is a bundle of micro-canonical ensembles (uniform on $\left\{ \Upgamma_{\varepsilon_i} \right\}$).
In the following, this recursive relation is employed to obtain a nested expression for the partition function.

Let $\Upgamma$ decompose into $\bigcup_{\varepsilon} \Upgamma_{\varepsilon}$ as in
\begin{equation} \tag{\ref{eq:canonical-distribution:energy-representation:partition}}
    Z(\beta) = \underbrace{ \int_{[0, \infty)} \lambda(\dd{\varepsilon})\, Z_{\varepsilon}\, e^{-\beta \varepsilon} }_{ \mathcal{Z}(Z_{\varepsilon}) } \;.
\end{equation}
Decomposing $\Upgamma_{\varepsilon}$ further into $\Upgamma_{\varepsilon'} \cup \Upgamma_{\upsilon'}$ and coarse-graining with respect to $\Upgamma_{\upsilon'}$, we may write $Z_{\varepsilon}$ as
\begin{equation} \label{eq:partition-function:from-coarse-graining}
    Z_{\varepsilon}
    = \int_{\Upgamma_{\varepsilon} \setminus \Upgamma_{\upsilon'}} \lambda(\dd{\alpha})\, e^{- \beta E_{1}(\alpha)}
\;,
\end{equation}
where $\beta$ is chosen to constrain $\left< E_1 \right>_{P_{\varepsilon}}$ to $\mathcal{E}_1$, cf. \cref{eq:maximisation:for-coarse-graining,eq:canonical-distribution:from-coarse-graining}.
To determine the energy representation of $Z_{\varepsilon}$, suppose $E_1(\alpha)$ maps any $\alpha \in \Upgamma_{\varepsilon} \setminus \Upgamma_{\upsilon'}$ to $\Omega_{\varepsilon} \subset [0, \infty)$.
Then, the right-hand side of \cref{eq:partition-function:from-coarse-graining} may be written as
\[
    \int_{\Omega_{\varepsilon}} (\lambda \circ E_1^{-1})(\dd{\varepsilon'})\, e^{- \beta \varepsilon'}
    = \int_{\Omega_{\varepsilon}} \lambda(\dd{\varepsilon'})\, Z_{\varepsilon'}\, e^{- \beta \varepsilon'}
\;,
\]
cf. \cref{eq:canonical-distribution:energy-representation:partition}.
Thus, $Z_{\varepsilon}$ may be eliminated in favour of $Z_{\varepsilon'}$:
\[
    \mathcal{Z}(Z_{\varepsilon'})
    = \int_{[0, \infty)} \lambda(\dd{\varepsilon}) \left( \int_{\Omega_{\varepsilon}} \lambda(\dd{\varepsilon'}) Z_{\varepsilon'} e^{-\beta \varepsilon'} \right) e^{-\beta \varepsilon}
\;.
\]
To emphasise the emerging pattern, let $w_1(\varepsilon) = \lambda(\Omega_{\varepsilon})$, and notice that $\mu_1(\cond{\tau}{\varepsilon}) = \int_{\tau \cap \Omega_{\varepsilon}} \lambda(\dd{\varepsilon'}) \frac{1}{w_1(\varepsilon)}$ defines a conditional probability for $\tau \in \mathfrak{B}\big(\Omega_{\varepsilon}\big)$, cf. \cref{eq:micro-canonical-ensemble:distribution:conditional}.
Introducing $\varepsilon = \varepsilon_0$, $\varepsilon' = \varepsilon_1$ and $[0, \infty) = \Omega_{\varepsilon_{-1}}$, the above can be written as
\begin{widetext}
\begin{equation*}
    \mathcal{Z}(Z_{\varepsilon_1})
    = \int_{\Omega_{\varepsilon_{-1}}} \lambda(\dd{\varepsilon_0})\, e^{-\beta \varepsilon_0} w_1(\varepsilon_0) \int_{\Omega_{\varepsilon_0}} \mu_1(\cond{\dd{\varepsilon_1}}{\varepsilon_0})\, e^{-\beta \varepsilon_1} Z_{\varepsilon_1}
\;.
\end{equation*}
In this scheme, $\mathcal{Z}(Z_{\varepsilon_1})$ describes the partition function on 1\textsuperscript{st} coarse graining.
Similarly, let $w_{i}(\varepsilon_{i-1}) = \lambda(\Omega_{\varepsilon_{i-1}})$, such that $\mu_{i}(\cond{\dd{\varepsilon_{i}}}{\varepsilon_{i-1}}) = \lambda(\dd{\varepsilon_{i}}) \frac{1}{w_{i}(\varepsilon_{i-1})}$.
Upon $n$\textsuperscript{th} coarse graining this becomes:
\begin{equation} \label{eq:partition-function:from-coarse-graining:flow-form}
    \mathcal{Z}(Z_{\varepsilon_n})
    = \left( \prod_{i=0}^{n} \int_{\Omega_{\varepsilon_{i-1}}} \mu_{i}(\cond{\dd{\varepsilon_{i}}}{\varepsilon_{i-1}})\, e^{- \beta \varepsilon_{i}} w_{i}(\varepsilon_{i-1}) \right) Z_{\varepsilon_n}
\;,
\end{equation}
where $\mu_0(\cond{\dd{\varepsilon_0}}{\varepsilon_{-1}}) = \lambda(\dd{\varepsilon_0})$ and $w_0(\varepsilon_{-1}) = 1$.
\end{widetext}
\Cref{eq:partition-function:from-coarse-graining:flow-form} should be understood as a path integral over a descending chain $[0, \infty) \supset \ldots \supset \Omega_{\varepsilon_{n}}$
In terms of micro-states, $\mathfrak{B}(\Upgamma) \supset \mathfrak{B}(\Upgamma_{\varepsilon_{0}}) \supset \ldots \supset \mathfrak{B}(\Upgamma_{\varepsilon_{n}})$ is the chain of $\sigma$-algebras of configurations that is involved in this coarse-graining procedure.
Intuitively, each $\Omega  \in \mathfrak{B}(\Upgamma_{\varepsilon_i})$ is some configuration of micro-states and it is suggesting to call $\Omega$ a meso-state at $i$\textsuperscript{th} resolution to emphasise the role of coarse graining as the bridge between micro-states and macro-states, cf.~\citet{Esposito:2012}.

In principle, it's reasonable to expect that $Z_{\varepsilon_0}, \ldots, Z_{\varepsilon_n}$ terminates at one, because it is a sequence of ever decreasing partition sums, however, $\mathcal{Z}(1)$ may require the limit of $n \to \infty$.
If $\mathcal{Z}(1)$ exists, this path integral determines $Z(\beta)$, cf. \cref{eq:canonical-distribution:energy-representation:partition}.

As \cref{eq:partition-function:from-coarse-graining:flow-form} shows, only the knowledge of $i-1$\textsuperscript{th} configuration is needed to determine the $i$\textsuperscript{th} configuration, which means that the stochastic process with transition probabilities $\{ \mu_i(\cond{\varepsilon_{i}}{\varepsilon_{j}}) \}$ is Markov.

\subsubsection{Ergodic decomposition of the canonical distribution}

Let $\left\{ \xi_t \right\}$ be a flow on $\Upgamma$, such that $\lambda$ is $\left\{ \xi_t \right\}$-invariant, and consider $\big( \Upgamma, \mathfrak{B}(\Upgamma), P_{\beta}, \left\{ \xi_{t} \right\} \big)$ as the dynamical system.
Assuming $\mathfrak{B}(\Upgamma_{\mathcal{E}}) = \left\{ \cond{\omega \in \mathfrak{B}(\Upgamma)}{E(\omega) = \mathcal{E}} \right\}$ is an invariant $\sigma$-algebra, $P_{\beta}$ is $\left\{ \xi_t \right\}$-invariant, since $\xi_{-t} e^{-\beta E(\omega_t)} = e^{- \beta E(\omega_{0})}$, cf. \cref{eq:canonical-distribution:energy}.
Thus, the sequence $\xi_0 E, \ldots, \xi_T E$ may be identified with a stationary stochastic process.

Similarly, let $\mathfrak{B}(\Upgamma_{\varepsilon}) = \left\{ \cond{\omega \in \mathfrak{B}(\Upgamma)}{E(\omega) = \varepsilon} \right\}$.
In order to derive
\begin{equation} \tag{\ref{eq:canonical-distribution:ergodic-decomposition}}
    P_{\beta}(\Omega)
    = \int_{[0, \infty)} \eta_{\beta}(\dd{\varepsilon}) \frac{1}{Z(\beta)} \underbrace{ P\big(\cond{\Omega}{\mathfrak{B}(\Upgamma_{\varepsilon}})\big) }_{ P_{\varepsilon}(\Omega) }
\;,
\end{equation}
$\Upgamma$ was decomposed as $\bigcup_{\varepsilon} \Upgamma_{\varepsilon}$, where $\mathfrak{B}(\Upgamma) \supset \mathfrak{B}(\Upgamma_{\varepsilon})$.
If $P_{\varepsilon}$ is $\left\{ \xi_t \right\}$-ergodic for (almost) any $\varepsilon$, Birkhoff's theorem shows that distinct initial conditions contribute to $P_{\beta}$ collectively via $\left\{ P_{\varepsilon} \right\}$, cf. \cref{eq:Birkhoff-theorem}.
In other words, $\varepsilon \mapsto P_{\varepsilon}$ maps $[0, \infty)$ onto the space of ergodic measures, and $\frac{1}{Z(\beta)} \eta_{\beta}$ is a (probability) measure on the set of ergodic measures under this mapping, cf.~\citet{Georgii:2011}.
Hence, \cref{eq:canonical-distribution:ergodic-decomposition} describes the ergodic decomposition of $P_{\beta}$, stationary with respect to $\left\{ \xi_t \right\}$.
    \footnote{If $P_{\varepsilon}$ is not ergodic, we may decompose it further via the coarse-graining procedure from \cref{sec:nested-partition-function-in-the-energy-representation} and check ergodicity there.}

As a closing remark, in statistical mechanics $\Upgamma$ stands for the phase space and the energy function $E(\omega)$ corresponds to the Hamiltonian $H(\omega)$.
Then, $\varphi_{t} : \omega(0) \mapsto \omega(t)$ is a measurable mapping on $\big( \Upgamma, \mathfrak{B}(\Upgamma) \big)$ for any $t \in \mathbb{R}$ which is determined by integrating Hamilton's equations of motion.
The group $\left\{ \varphi_t \right\}$ is called phase flow, and it may be shown that $\lambda : \mathfrak{B}(\Upgamma) \to [0, \infty]$ is a $\left\{ \varphi_t \right\}$-invariant (Liouville) measure, cf.~\citet{Arnold:1989}.
In this case,
\begin{equation*}
    P_{\beta}(\Omega) = \int_{\Omega} \lambda(\dd{\omega})\, \frac{1}{Z(\beta)} e^{-\beta H(\omega)}
\end{equation*}
is known as Gibbs measure, which is $\left\{ \varphi_t \right\}$-invariant for any invariant $\Omega \in \mathfrak{B}(\Upgamma_{\varepsilon})$.

\section{Conclusions} \label{sec:Conclusions}

In this article, I have discussed micro-canonical (\labelcref{sec:Micro-canonical-ensembles}) and canonical ensembles (\labelcref{sec:Canonical-ensembles}) as probability spaces in a measure-theoretical approach.

Notably, in \cref{sec:energy-representation-of-the-canonical-ensemble} it was shown that the canonical distribution in the energy representation gives rise to a projection operator $\mathcal{P}_{\beta}$.
In Mori-Zwanzig formalism, this operator is central to the coarse-graining procedure and it may be related to the conditional expectation of observables at observed energy~\cite{Chorin:2000}.

As shown in \cref{para:coarse-graining}, the coarse graining procedure was introduced to derive the canonical ensemble from the micro-canonical ensemble.
Therein, micro-states and their configurations were introduced as elements of a $\sigma$-algebra on which the probability measure is defined.

Finally, in \cref{sec:nested-partition-function-in-the-energy-representation}, the coarse graining procedure was applied to the partition function in the energy representation which lead to a path integral and a Markov process.
Since this is quite analogous to the construction of Wilson's renormalisation group -- based on coarse graining on a lattice~\cite{Kardar:2007} -- it would be interesting to study the algebraic properties of the present coarse-graining operator.

\section*{Acknowledgments}

I would like to express my gratitude to Ashutosh Dash, David Wagner and Lorenzo Gavassino for suggestions and fruitful discussions.

In preparation of this article large language models were used to evaluate the derivations and suggest relevant scientific sources.
The author assumes sole responsibility for any present errors.

\bibliography{bibliography}{}

\end{document}